\documentclass[11pt]{article}

\usepackage[final]{acl}

\usepackage{times}
\usepackage{latexsym}
\usepackage[T1]{fontenc}
\usepackage[utf8]{inputenc}
\usepackage{microtype}
\usepackage{inconsolata}

\usepackage{amsmath,amssymb}
\usepackage{graphicx}
\graphicspath{{figures/}}
\usepackage{booktabs}
\usepackage{tikz}
\usetikzlibrary{arrows.meta,positioning,shapes.geometric,fit,backgrounds,calc}

\definecolor{pblue}{HTML}{2A78D6}
\definecolor{porange}{HTML}{EB6834}
\definecolor{paqua}{HTML}{1BAF7A}
\definecolor{pink}{HTML}{52514E}
\definecolor{pbg}{HTML}{EEF4FC}

\newcommand{\eg}{\textit{e.g.}}

\title{ETHOGRAM: Clustering Tool-Use Traces by Executable Behavior}

\author{
\textbf{Harsh Amin$^{1}$, Evren Yortucboylu$^{2}$, Vishaal Kapoor$^{2}$, Sarthak Ahuja$^{2}$,} \\
\textbf{ Mariam Dundua$^{2}$, Neda Kordjazi$^{2}$, Rebecca Steinert$^{2}$} \\
$^{1}$University of British Columbia \quad $^{2}$Amazon \\
\texttt{\{yortuc,vishaalk,sarahuja,madundua,nedakord\}@amazon.com} \\
\texttt{rsteinrt@amazon.de}
}

\begin{document}

\maketitle

\begin{abstract}
Production LLM agents emit large volumes of tool-use traces, most of which repeat a small number of underlying procedures. We present ETHOGRAM, a system that clusters agent traces by their executed behavior, the ordered sequence of tool calls, rather than by the user request that triggered them, to distill redundant traffic into representative scenario candidates and surface traces that match no known behavior as potential drift for review. Two difficulties shape the design. Execution order carries signal, so we embed each tool call separately and align traces with Dynamic Time Warping (DTW); a controlled comparison shows order-agnostic optimal transport and retry-penalizing edit distance both do worse. And with no ground-truth labels, we validate with a label-free suite spanning three independent families (structure from the raw calls, a held-out cross-modal check on user text the clusterer never sees, and an LLM-perceptual audit), plus a matched-coverage test that separates real gains from methods that merely cluster fewer traces. On two production corpora from different agent architectures, per-call embedding with DTW raises tool-set contrast, an embedding-independent measure of how much more tool vocabulary traces share within a cluster than across clusters, by about 24\% over the deployed baseline, and in production it distills recurring traffic into a few hundred candidate regression scenarios.
\end{abstract}


\section{Introduction}
\label{sec:intro}

A deployed LLM agent accumulates thousands of tool-use traces a day, yet most repeat a small set of underlying procedures: a user who types ``my inbox is full'' and one who types ``I can't receive email'' can trigger the identical mailbox-quota-reset procedure. Knowing which \emph{distinct} behaviors a corpus contains is useful in two ways: each recurring behavior becomes a candidate regression-test scenario standing in for its thousands of near-duplicates (still needing an oracle, \S\ref{sec:deployment}), and a trace matching nothing seen before is a candidate drift signal worth reviewing before it causes a field regression. This paper recovers that set of behaviors from traces alone.

An \emph{agent trace} is the ordered record of tool calls, arguments, and results in a session. Agent frameworks such as LangGraph and AutoGen emit exactly this structure as a byproduct of every run~\cite{yao2022react,patil2023gorilla,qin2023toolllm}, so the data is already available; what is missing is a way to organize it by behavior. Manually curated test suites do not scale and drift out of sync with real usage, so we build the catalog bottom-up from production traffic.

No behavior labels exist, so we treat this as unsupervised clustering, and it differs from ordinary text clustering in two ways that drive the design. First, the relevant notion of similarity is \emph{behavioral}: two traces are equivalent if they invoke the same tools in a compatible order, regardless of how the user phrased the request. Second, execution order usually carries signal: reading a knowledge base \emph{then} filing a ticket is an informed action, filing \emph{then} reading is a blind one. This is not always so, since two independent requests in one utterance may run in either order with the same result, so we target single-goal procedures and segment multi-goal sessions before clustering. With no labels, validation is as much of the problem as clustering (\S\ref{sec:validation}).

We call the framework ETHOGRAM. Its contributions are:
\begin{enumerate}
    \item \textbf{A behavioral clustering method for agent traces} that embeds each tool call separately, aligns traces with order-aware Dynamic Time Warping, and clusters with ensemble HDBSCAN, plus LLM-based segmentation of multi-goal sessions (\S\ref{sec:method}).
    \item \textbf{A label-free validation methodology} that combines three independent signal families (structural, cross-modal, and LLM-perceptual) under a win rule that credits a change only when independent families agree and the gain survives a matched-coverage test (\S\ref{sec:validation}).
    \item \textbf{A controlled distance comparison} establishing that order-agnostic optimal transport and retry-penalizing edit distance both lose to DTW on sequential agent traces (Appendices~\ref{app:distance}--\ref{app:elastic}).
\end{enumerate}

We evaluate on two production corpora with deliberately contrasting architectures: RAG-Agent, read-dominated, and IT-Agent, mixed read/write (\S\ref{sec:experiments}), both under active monitoring in the deployed system (\S\ref{sec:deployment}).

\section{Problem Formulation}
\label{sec:problem}

\paragraph{Traces and episodes.} An agent trace $\tau = (c_1, \ldots, c_T)$ is an ordered sequence of tool calls, each $c_i = (\texttt{name}_i, \texttt{args}_i, \texttt{result}_i)$, of varying length $T$. We keep it variable-length and pair it with an order-aware distance, since aggregating per-call features to a fixed-dimensional vector discards execution order. The raw user request is excluded from the clustering input (its language volume overwhelms the tool-procedure signal) and kept only for validation and display. The unit of clustering is the \emph{episode}, the contiguous subsequence serving one user goal: clustering a whole multi-goal session would blend two procedures into one vector, so we segment such sessions first (\S\ref{sec:segmentation}).

\paragraph{Behavior vs.\ intent.} We distinguish \emph{behavioral} equivalence (traces execute the same tool-call procedure: same tools, argument patterns, and compatible order) from \emph{intent} equivalence (the opening requests express the same goal, regardless of execution path). These axes turn out to be nearly independent: measuring agreement with the Adjusted Rand Index (ARI)~\cite{hubert1985comparing}, clustering on intent text alone agrees only weakly with the behavioral partition (ARI $0.07$ on IT-Agent, $0.19$ on RAG-Agent; Appendix~\ref{app:extra}, Figure~\ref{fig:ortho}). Intent groups traces by topic, behavior by executed procedure: complementary, not substitutable~\cite{perkins2019dialogintent,lin2020cdac,zhang2021deepaligned}. Its role here is a held-out validation signal (\S\ref{sec:validation}) and dashboard display, never a clustering input.

\paragraph{Objective.} We sort traces into groups that each capture one recurring behavior, setting the rest aside as noise; the groups form the agent's \emph{ethogram}. A good partition $\mathcal{C} = \{C_1, \ldots, C_k, \mathcal{N}\}$ (i) puts behaviorally similar traces together (high within-group tool-set homogeneity), (ii) maximizes coverage $1-|\mathcal{N}|/N$ \emph{without} collapsing everything into one group, and (iii) is deterministic (rerun-stability ARI ${=}1.0$).


\section{Method}
\label{sec:method}

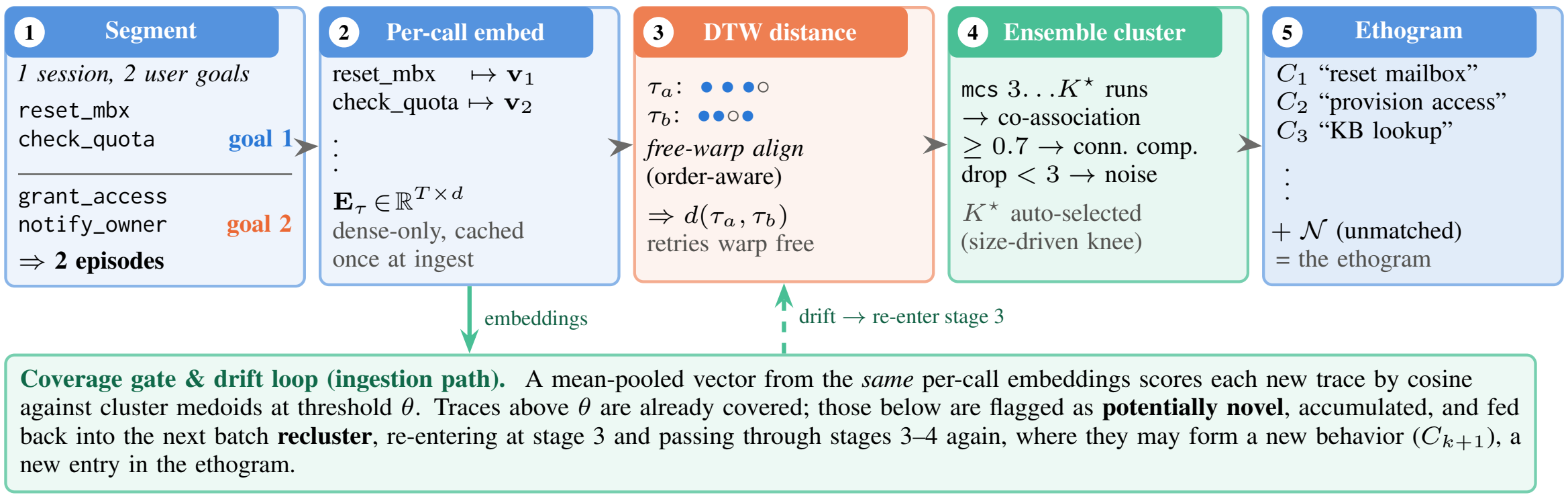
\begin{figure*}[t]
\centering
\begin{tikzpicture}[
    font=\scriptsize,
    hdr/.style={font=\bfseries\scriptsize, text=white, inner sep=2pt},
    numcirc/.style={circle, fill=white, text=black, font=\bfseries\tiny,
                    inner sep=0.6pt, minimum size=3mm},
    box/.style={draw, rounded corners=2.5pt, thick, minimum height=27mm,
                text width=27mm, align=left, inner sep=3.5pt, anchor=north west,
                font=\scriptsize},
    titlebar/.style={rounded corners=2.5pt, minimum width=27mm, minimum height=5mm,
                     anchor=north west, inner sep=1.5pt, font=\bfseries\scriptsize, text=white},
    arr/.style={-{Stealth[length=2.4mm]}, very thick, pink!85},
    band/.style={draw=paqua!60, fill=paqua!8, rounded corners=2.5pt, thick,
                 inner sep=4pt, align=left, font=\scriptsize},
    tint1/.style={fill=pblue!8, draw=pblue!55},
    tint2/.style={fill=porange!8, draw=porange!55},
    tint3/.style={fill=paqua!10, draw=paqua!60},
]
\def\bw{31mm}   

\node[box, tint1] (b1) at (0,0) {%
  \\[3.2mm]
  \textit{1 session, 2 user goals}\\[0.8mm]
  \texttt{reset\_mbx}\\
  \texttt{check\_quota}\hfill\textcolor{pblue}{\textbf{goal 1}}\\
  \textcolor{pink}{\rule{\linewidth}{0.4pt}}\\
  \texttt{grant\_access}\\
  \texttt{notify\_owner}\hfill\textcolor{porange}{\textbf{goal 2}}\\[0.8mm]
  $\Rightarrow$ \textbf{2 episodes}};
\node[titlebar, fill=pblue!80] (t1) at (b1.north west) {\phantom{9}\ Segment};
\node[numcirc] at ($(t1.west)+(2.5mm,0)$) {1};

\node[box, tint1] (b2) at (\bw,0) {%
  \\[3.2mm]
  reset\_mbx\phantom{xx} $\mapsto \mathbf{v}_1$\\
  check\_quota $\mapsto \mathbf{v}_2$\\
  $\vdots$\\[1mm]
  $\mathbf{E}_\tau\!\in\!\mathbb{R}^{T\times d}$\\
  \textcolor{pink}{dense-only, cached}\\
  \textcolor{pink}{once at ingest}};
\node[titlebar, fill=pblue!80] (t2) at (b2.north west) {\phantom{9}\ Per-call embed};
\node[numcirc] at ($(t2.west)+(2.5mm,0)$) {2};

\node[box, tint2] (b3) at (2*\bw,0) {%
  \\[3.2mm]
  $\tau_a$:\, {\color{pblue}$\bullet\bullet\bullet$}{\color{pink}$\circ$}\\
  $\tau_b$:\, {\color{pblue}$\bullet\bullet$}{\color{pink}$\circ$}{\color{pblue}$\bullet$}\\[0.5mm]
  \textit{free-warp align}\\
  (order-aware)\\[1mm]
  $\Rightarrow d(\tau_a,\tau_b)$\\
  \textcolor{pink}{retries warp free}};
\node[titlebar, fill=porange!85] (t3) at (b3.north west) {\phantom{9}\ DTW distance};
\node[numcirc] at ($(t3.west)+(2.5mm,0)$) {3};

\node[box, tint3] (b4) at (3*\bw,0) {%
  \\[3.2mm]
  \texttt{mcs} $3\!\ldots\!K^\star$ runs\\
  $\to$ co-association\\
  $\ge 0.7 \to$ conn.\ comp.\\
  drop $<3 \to$ noise\\[1mm]
  \textcolor{pink}{$K^\star$ auto-selected}\\
  \textcolor{pink}{(size-driven knee)}};
\node[titlebar, fill=paqua!80] (t4) at (b4.north west) {\phantom{9}\ Ensemble cluster};
\node[numcirc] at ($(t4.west)+(2.5mm,0)$) {4};

\node[box, tint1, fill=pblue!14] (b5) at (4*\bw,0) {%
  \\[3.2mm]
  $C_1$ ``reset mailbox''\\
  $C_2$ ``provision access''\\
  $C_3$ ``KB lookup''\\
  $\ \vdots$\\[1mm]
  $+\ \mathcal{N}$ (unmatched)\\
  \textcolor{pink}{= the ethogram}};
\node[titlebar, fill=pblue!80] (t5) at (b5.north west) {\phantom{9}\ Ethogram};
\node[numcirc] at ($(t5.west)+(2.5mm,0)$) {5};

\foreach \a/\b in {b1/b2,b2/b3,b3/b4,b4/b5}{
  \draw[arr] (\a.east) -- (\b.west);}

\node[band, anchor=north west, text width=148mm]
     (gate) at ($(b1.south west)+(0,-6.5mm)$) {%
  \textbf{\textcolor{paqua!60!black}{Coverage gate \& drift loop (ingestion path).}}\;
  A mean-pooled vector from the \emph{same} per-call embeddings scores each new trace by cosine
  against cluster medoids at threshold $\theta$. Traces above $\theta$ are already covered; those
  below are flagged as \textbf{potentially novel}, accumulated, and fed back into the next batch
  \textbf{recluster}, re-entering at stage~3 and passing through stages~3--4 again, where they may form a new behavior ($C_{k+1}$), a new entry in the ethogram.};
\draw[arr, paqua!80] (b2.south) -- (b2.south |- gate.north)
     node[midway, right, font=\tiny, text=paqua!55!black]{embeddings};
\draw[arr, paqua!80, dashed] (b3.south |- gate.north) -- (b3.south)
     node[midway, right, font=\tiny, text=paqua!55!black]{drift $\to$ re-enter stage 3};
\end{tikzpicture}
\caption{The behavioral clustering pipeline. \textbf{(1)}~Multi-goal sessions are segmented into single-goal \emph{episodes}. \textbf{(2)}~Each tool call is embedded independently into a per-call matrix $\mathbf{E}_\tau$, cached once at ingestion for determinism. \textbf{(3)}~DTW aligns episodes order-aware, warping retries at zero cost. \textbf{(4)}~Ensemble HDBSCAN over \texttt{mcs}~$3$--$K^\star$ feeds a co-association connected-components finalizer. \textbf{(5)}~The clusters plus a noise set form the \emph{ethogram}. On the ingestion path (bottom band), an order-blind mean-pool coverage gate flags potentially novel traces; the dashed arrow shows them re-entering at stage~3, so a new behavior enters the catalog only once it clusters. Tool names are illustrative.}
\label{fig:pipeline}
\end{figure*}

Our distance is Dynamic Time Warping (DTW)~\cite{sakoe1978dtw}, the standard order-aware alignment for unequal-length sequences. Because warping (stretching or repeating elements, never reordering) is free, two traces differing only in retry count align at zero cost while a reordering (read-then-write vs.\ write-then-read) cannot be hidden; \S\ref{sec:dtw} gives the objective, Appendix~\ref{app:distance} the case against alternatives.

The pipeline processes a raw trace corpus through five stages: serialization, per-call embedding, DTW distance, ensemble clustering, and coverage gating (Figure~\ref{fig:pipeline}). A central requirement is \emph{determinism}: the pipeline must produce bit-identical output on repeated runs, because it reconciles new clusters against previous batches and triggers downstream test generation. The stages that use hosted LLMs (the segmenter and, optionally, a hosted encoder) are not bit-stable, so we \emph{cache their outputs at ingestion} (\S\ref{sec:serializer}); every re-run then reads frozen vectors and boundaries. Seeding is not enough, since providers do not guarantee identical outputs over time even at fixed seed and temperature~0, so caching buys reproducibility, ruling out components that cannot be frozen.

\subsection{Per-Call Serialization}
\label{sec:serializer}

To embed a tool call with a text encoder, we first \emph{serialize} it: render the call (its name, arguments, and result) into one canonical text string via a fixed deterministic rule set that drops fields with no behavioral signal (timestamps, request IDs), normalizes bounded-variation fields (boolean flags), keeps signal-carrying fields (tool name, key arguments), and truncates results to 50 characters. An ablation study shows the serializer sits on a robust plateau (every variant ARI $\geq 0.61$), with one instructive exception that keeps it tool-agnostic (\S\ref{sec:experiments}, Appendix~\ref{app:extra}).

\subsection{Per-Call Embedding}

Rather than pooling an entire trace into a single vector, we embed \emph{each serialized call independently} using a dense text encoder (BGE-M3~\cite{chen2024m3embedding,xiao2024cpack} or Cohere embed-v4). This produces a variable-length matrix $\mathbf{E}_\tau \in \mathbb{R}^{T \times d}$ for each trace of length $T$.

Embedding each call separately keeps the tool-name signal from being averaged away: when a trace is pooled into one vector and the tool vocabulary is small, tool names drown and clusters form on argument patterns instead of procedures (cf.\ late-interaction retrieval~\cite{khattab2020colbert,reimers2019sentencebert}). It also removes the need for the earlier pipeline's sparse lexical channel~\cite{formal2021splade}, whose gain does not survive matched coverage (\S\ref{sec:experiments}); the encoder is quality-free here, with Cohere embed-v4 and BGE-M3 tied (Appendix~\ref{app:extra}).

\subsection{Dynamic Time Warping Distance}
\label{sec:dtw}

The objective DTW minimizes, for two trace embeddings $\mathbf{E}_a \in \mathbb{R}^{T_a \times d}$ and $\mathbf{E}_b \in \mathbb{R}^{T_b \times d}$, is
\begin{equation}
    \text{DTW}(\mathbf{E}_a, \mathbf{E}_b) = \min_{\pi \in \mathcal{A}(T_a, T_b)} \sum_{(i,j) \in \pi} d_{\cos}\bigl(\mathbf{e}_a^{(i)}, \mathbf{e}_b^{(j)}\bigr)
\label{eq:dtw}
\end{equation}
where $d_{\cos}(\mathbf{u}, \mathbf{v}) = 1 - \mathbf{u}\cdot\mathbf{v} / (\lVert\mathbf{u}\rVert\,\lVert\mathbf{v}\rVert)$ is $1$ minus cosine similarity and $\pi \in \mathcal{A}(T_a, T_b)$ is a \emph{monotone alignment} (advancing by $(\!+\!1,0)$, $(0,\!+\!1)$, or $(\!+\!1,\!+\!1)$; monotonicity forbids reordering). We normalize by $T_a{+}T_b$ for comparability and impose no Sakoe--Chiba band~\cite{sakoe1978dtw}: warping is free, the right model for the retries and polling loops pervasive in agent traces (Appendix~\ref{app:distance}, Figure~\ref{fig:dtw_example}). For the coverage gate (\S\ref{sec:gate}), which needs a point-to-point similarity, we mean-pool the same per-call embeddings.

\subsection{Ensemble HDBSCAN with Co-Association Finalizer}

We apply HDBSCAN~\cite{campello2013hdbscan,mcinnes2017hdbscan} in an ensemble inspired by evidence accumulation~\cite{fred2005evidence} and multi-level clustering across granularities~\cite{singh2017multi}: run HDBSCAN at every \texttt{min\_cluster\_size} $\in \{3,\ldots,K^\star\}$, build a co-association matrix $A_{ij}$ (fraction of runs grouping traces $i,j$), then link pairs with $A_{ij}\geq\theta$ ($\theta{=}0.7$) into connected components, dropping components of size $<3$ to noise. Linking by threshold and connected components (rather than a second HDBSCAN pass, which we found order-dependent) makes the finalizer deterministic (ARI ${=}1.0$); the threshold is inert because $A$ is sharply bimodal (96.8\% of entries at $0.0$, 2.3\% at $1.0$), so any $\theta\in[0.5,0.8]$ gives the same partition. The ceiling $K^\star$ is auto-selected per run by a knee on the contrast curve because its location depends on corpus size (\S\ref{sec:experiments}).

\subsection{Episode Segmentation}
\label{sec:segmentation}

Before clustering, a conservative LLM segmenter (Claude Haiku, temperature~0, biased toward ``when in doubt, keep together'') reads the conversation and emits boundary turn-indices, reaching boundary-F1 $0.917$ on a 19-session gold set (inter-rater ceiling $0.93$) where lexical and changepoint segmenters degrade. Boundaries are cached by session ID, so clustering stays bit-identical on rerun. Segmentation is the only refinement that lifts the embedding-independent metric ($+0.026$, $p<0.001$) rather than just the internal geometry, and 256 whole-session-noise sessions become clusterable after splitting. We require $\geq 3$ calls per episode, applying the floor at the session level to recover thin episodes without admitting single-call noise.

\subsection{Coverage Gate}
\label{sec:gate}

At ingestion each new trace is scored against cluster centroids by mean-pooled cosine similarity; those below a calibrated threshold $\theta$ are flagged as potentially novel and queued for the next recluster. This mean-pool is order-blind, so the gate is a first-stage \emph{recall filter}, not the final novelty decision, and its AUC $>0.99$ (Youden's J on held-out membership) reflects reproduction of existing membership rather than drift efficacy; an order-aware two-stage gate is future work.


\section{Validation Without Labels}
\label{sec:validation}

With no ground truth, a single internal index such as silhouette is not enough: it rewards whatever geometry the embedding produces, so a method can score well while grouping unrelated traces~\cite{rousseeuw1987silhouettes,liu2008sigclust}. We build validation around one principle, \emph{no method should look good without actually grouping behavior}, and report metrics from three independent families.

\paragraph{Structural (primary).} \textbf{Tool-set contrast} is computed from the raw tool calls, outside the embedding the clustering optimizes, so the algorithm cannot inflate it. With $\text{tools}(\tau)$ the set of tool names in $\tau$ and $J$ their Jaccard overlap, for a partition $\mathcal{C}$ it is mean within-cluster minus mean between-cluster overlap:
\begin{equation}
\text{TS}(\mathcal{C}) = \!\!\operatorname*{mean}_{a,b\ \text{same}}\!\! J(\tau_a,\tau_b) \;-\; \!\!\operatorname*{mean}_{a,b\ \text{diff.}}\!\! J(\tau_a,\tau_b).
\label{eq:tset}
\end{equation}
\textbf{Sequence contrast} replaces $J$ with an ordered-overlap similarity $\text{LCS}(\tau_a,\tau_b)/\max(T_a,T_b)$ over the tool-name sequences, rewarding clusters whose members call the same tools \emph{in the same order}, the axis that order-agnostic distances fail to improve.

\paragraph{Cross-modal.} \textbf{Held-out intent contrast} is a cross-modal sanity check, not ground truth (behavior and intent are near-orthogonal, \S\ref{sec:problem}): it embeds each trace's opening user request (never seen by the clusterer) and measures within- vs.\ between-cluster cosine similarity under the behavioral partition. A positive value shows behavioral clusters also group semantically related requests, corroborating the partition without adjudicating it: RAG-Agent $+0.197$, IT-Agent $+0.079$, both far above their permutation nulls.

\paragraph{LLM-perceptual.} A judge~\cite{zheng2023judging} shown three traces from one cluster plus an intruder from another identifies the odd one out at ${\sim}0.99$ (topic intrusion~\cite{chang2009reading,lau2014machinereading}). This saturates once clusters are tool-homogeneous, so a harder blind panel of eight judges also scores coherence and head-to-head preference under a locked rubric enforcing \emph{entity independence}: two traces that reset quotas for different users are the same procedure and must be scored the same (model, prompts, rubric in Appendix~\ref{app:judge}).

\paragraph{Guards and the win rule.} Two guards keep a gain honest. \textbf{Matched-coverage $\Delta$} re-scores both methods on only the traces both clustered, since a method can raise contrast simply by sending hard traces to noise; a positive shared-set $\Delta$ means real structure (this is what rejects the sparse channel, \S\ref{sec:method}). \textbf{Null-model significance} shuffles cluster labels $1{,}000$ times (sizes preserved) and compares~\cite{liu2008sigclust}; observed contrast exceeds all permutations, so we report $p<0.001$ (not a $z$-score, which with $1{,}000$ draws would overstate the resolution). These seven metrics are not independent: tool-set contrast, its significance, and its matched-coverage re-scoring are one quantity three ways, and the two LLM checks share a family, so they collapse to three families (structural, cross-modal, LLM-perceptual), and we claim no human-judgment family. A change is a \textbf{win} only if no metric regresses, at least two independent families improve, and matched-coverage confirms the gain is structure, not coverage-shedding.


\section{Experiments and Results}
\label{sec:experiments}

\subsection{Corpora}

We evaluate on two production corpora with deliberately contrasting architectures (Table~\ref{tab:corpora}). \textbf{RAG-Agent} is a retrieval-augmented enterprise assistant dominated by knowledge-base reads, with high noise (64.8\%) because its one-off queries rarely recur; \textbf{IT-Agent} is an IT-support agent mixing reads and writes, with low noise (13.3\%). \textbf{Extended-Agent} is the full multi-turn session log behind RAG-Agent, segmented into 6{,}800 episodes; ``Extended'' is the wider multi-turn \emph{scope}, not a larger count, and it is the corpus for all distance and ceiling experiments.

\begin{table}[t]
\centering
\caption{Corpora and which experiments use each. RAG-Agent and IT-Agent come from a single organization; see Limitations.}
\label{tab:corpora}
\small
\begin{tabular}{lccc}
\toprule
& \textbf{RAG-Agent} & \textbf{IT-Agent} & \textbf{Extended} \\
\midrule
Raw traces & 8{,}314 & 496 & 7{,}558 \\
Clusterable & 7{,}558 & 496 & 6{,}800 ep. \\
Tools & 20+ & 15 & 20+ \\
Noise \% & 64.8 & 13.3 & 51.5 \\
Unit & session & session & episode \\
\bottomrule
\end{tabular}
\end{table}

\subsection{Baseline and Ablations}

Our baseline, \emph{Deployed-Baseline}, is the clustering pipeline this work replaces (whole-trace embedding with a dense-sparse hybrid distance), so gains are measured against a running system, not a strawman. We ablate one serializer or distance parameter at a time (dense-sparse mixing weight, result-truncation length, and field inclusion), holding everything else fixed (Appendix~\ref{app:extra}, Table~\ref{tab:ablations}). Every variant produces flat contrast, so the improvements below (per-call embedding, DTW, segmentation) are \emph{architectural}, not tuning. The one exception is instructive: dropping read-\emph{calls} on RAG-Agent destroys the partition (ARI $0.06$), so read calls \emph{are} the behavioral signal there and the serializer stays tool-agnostic (Appendix~\ref{app:extra}).

\subsection{Per-Call + DTW vs.\ the Deployed Baseline}

\begin{figure}[t]
\centering
\includegraphics[width=\columnwidth]{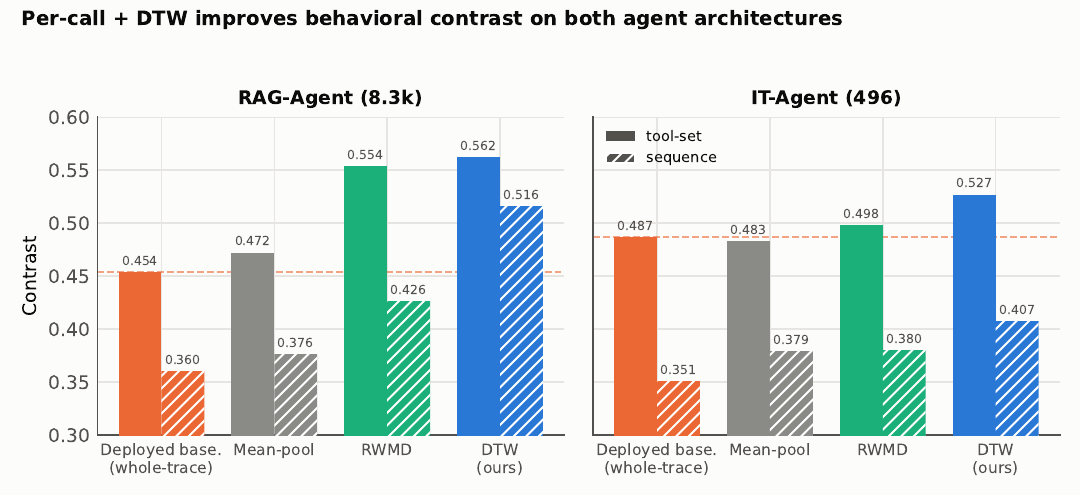}
\caption{Per-call + DTW vs.\ the whole-trace deployed baseline and two intermediate representations (IT-Agent panel uses BGE-M3; Appendix~\ref{app:extra} reports the Cohere run). Solid bars are tool-set contrast, hatched bars sequence contrast; the dashed line marks the baseline. DTW is the only method lifting both axes on both corpora; RWMD's tall solid but short hatched bar is the order-agnostic collapse made visible.}
\label{fig:methodgen}
\end{figure}

Replacing whole-trace pooling with per-call embedding + DTW improves \emph{both} structural axes on \emph{both} corpora (Figure~\ref{fig:methodgen}); on RAG-Agent the tool-set contrast gain is $\Delta = +0.107$ (95\% CI $[+0.075, +0.115]$). RWMD, the order-agnostic transport variant, matches DTW on tool-set contrast but its \emph{sequence} contrast collapses far below.

The gain is real structure, not DTW declining more hard traces. Under matched coverage the shared-set $\Delta$ stays positive on both axes and corpora ($+0.011$ on RAG-Agent, $+0.022$ on IT-Agent) while the rejected sparse channel turns negative ($-0.004$; Figure~\ref{fig:matched}). It sits below the raw $\Delta$ by construction (the intersection drops the traces the methods cluster differently), so we headline the raw $\Delta$ and use the shared-set $\Delta$ as the coverage-shedding guard. Held-out intent contrast is maintained ($0.197\to0.205$) and the intrusion score held ($0.99$), so the improvement costs nothing in cross-modal agreement or coherence.

\paragraph{Distance choice.} A controlled comparison varying only the distance gives DTW the best quality/coverage balance, with order-agnostic transport the consistent loser on sequence structure. Exact optimal transport ties on tool-set contrast ($0.525$ vs.\ DTW's $0.535$) but its sequence contrast collapses to $0.415$ (DTW $0.499$); on IT-Agent it loses on both axes at the \emph{least} coverage, so the loss is structure. Edit distance is mixed rather than beaten; a matched-coverage $\Delta$ across the family is the proper arbiter, leaving DTW best on Extended-Agent and best coverage-preserving on IT-Agent (Appendices~\ref{app:distance}--\ref{app:elastic}).

\subsection{Ensemble Ceiling and Stability}

The ensemble ceiling $K^\star$ is auto-selected per run rather than fixed. Widening it from \texttt{mcs} $\{3\text{--}7\}$ to $\{3\text{--}15\}$ on Extended-Agent is a \emph{coverage win at held quality}: coverage rises $+1.8$pp while the matched-coverage $\Delta$ is $+0.001$ (a tie). Because the knee uses the same contrast family scored later, we treat the ceiling as an operating choice, not independent evidence (Appendix~\ref{app:extra}). Crucially the right ceiling tracks \emph{corpus size}, not architecture: subsampling Extended-Agent to IT-Agent's scale flips the sign of the widening effect (a small corpus has too few members per behavior, so a wide ceiling over-merges), which is why the deployed system recomputes it per run with a coverage-guarded plateau knee (Appendix~\ref{app:extra}, Figure~\ref{fig:ceiling}).

The partition is stable and non-random: re-clustering on 20\% subsamples gives ARI $0.898$ (RAG-Agent) and $0.828$ (IT-Agent) against the full-corpus partition, rerun determinism is ARI ${=}1.0$ by construction, and every deterministic metric exceeds all $1{,}000$ label permutations ($p<0.001$). A blind eight-judge panel finds no coherence degradation (not significant at $n{=}16$; Appendix~\ref{app:extra}). A pure-LLM upper bound (ARI $0.84$ across runs, unstable names), noise recovery, cross-encoder parity, a symbolic baseline, and a ToolBench result are in Appendix~\ref{app:extra}.


\section{Deployment}
\label{sec:deployment}

Onboarding a new agent needs only a lightweight adapter that normalizes its raw traces into the common tool-call schema; the clustering, validation, and gating stages are agent-agnostic.

\paragraph{Cost.} Clustering runs as a periodic batch, not in the request path. A full recluster of Extended-Agent (${\sim}6{,}800$ episodes) from cached vectors takes about 13 minutes on one machine, dominated ($\sim$85\%) by the $O(T^2)$ DTW distance. Embed-once-at-ingestion amortizes embedding across reclusters, so reclustering cadence, not latency, is the operational lever.

\paragraph{Scenario generation.} A cluster is \emph{triggered} into a scenario only when it clears deployment thresholds (minimum trace count, at least two distinct users, a recency window), so one-off behaviors do not spawn spurious tests. Each triggered cluster yields one scenario \emph{seed} from its medoid trace, spliced byte-exactly from the parent session: a faithful replay of what the agent did, not an oracle for what it should do. RAG-Agent's clustered traffic distills to roughly 380 candidate scenarios, an order-of-magnitude cut in test-authoring surface~\cite{yoo2012regression,fraser2013wholesuite}; the store must redact sensitive arguments.

\paragraph{Drift detection.} Traces below the coverage-gate threshold are flagged as potential drift~\cite{gama2014conceptdrift,lu2020conceptdrift}; accumulated flagged traces are reclustered next batch, and a new triggered cluster surfaces for review: a candidate new behavior entering the catalog before it causes a field regression.

\section{Related Work}
\label{sec:related}

Process-mining trace clustering~\cite{song2008traceclustering,vanderaalst2004workflowmining,bose2009contextaware,deweerdt2013actitrac} is the closest framing but operates on \emph{symbolic} activity labels from a small alphabet; our contribution extends its long-established alignment distances to open-vocabulary, semantically-embedded calls, with the finding that free-warp alignment beats penalized edit distance. DTW clustering is standard for numeric time series~\cite{sakoe1978dtw,petitjean2011dba,aghabozorgi2015timeseries}; unlike soft-DTW~\cite{cuturi2017softdtw} or deep temporal clustering~\cite{madiraju2018deep} we prioritize determinism and interpretability. Agent benchmarks~\cite{qin2023toolllm,yao2024taubench,trivedi2024appworld,liu2024agentbench,jimenez2024swebench} measure \emph{how well} an agent performs on fixed tasks; we ask \emph{which behaviors} appear in organic traffic. Two contemporaneous efforts cluster recurring traces toward \emph{compilation} (TraceCompiler~\cite{elyadouni2026tracecompiler} into workflows, Muscle Memory~\cite{omran2026musclememory} into specialist agents) over whole-conversation embeddings; we instead treat clustering-and-validation as the contribution, embed per call, and validate without labels. Recent trace-analysis work~\cite{vu2026agentbehaviormining,lopezmiguel2026atlas,lu2026autotracegt,li2026traces} puts an LLM inside the induction loop, so yields no reproducible partition. Label-free evaluators~\cite{rousseeuw1987silhouettes,hennig2007stability,liu2008sigclust,zheng2023judging,liu2023geval} each capture one facet; ours is their \emph{composition} under a win rule requiring cross-family agreement.


\section{Conclusion}
\label{sec:conclusion}

Agent traces should be grouped by what they \emph{do}, not by what the user asked for: behavior and intent are near-orthogonal, so a tool-call-only, order-aware representation lifts tool-set contrast, our primary embedding-independent metric, by about 24\% over the deployed baseline. Without labels the claim is only as trustworthy as its evaluation, so the label-free suite is as much a contribution as the clustering, and two negative results (order-blind transport, penalized edit distance) support it.

\section*{Limitations}

\paragraph{Single-organization data.} Both corpora come from one organization's production agents; agreement across two contrasting architectures (read-dominated vs.\ read/write; 13\% vs.\ 65\% noise) is a within-organization credibility argument, not cross-organization generalization. The public ToolBench result (Appendix~\ref{app:extra}) is significant but weak, because no public corpus of \emph{organic} agent traffic with behavioral recurrence exists. A second organization's organic traffic is the strongest open generalization test.

\paragraph{Deployment efficacy unmeasured.} We validate clustering quality, not downstream outcomes: a generated scenario is a faithful replay that still needs an oracle before it is a test (\S\ref{sec:deployment}), so a \emph{bad} execution could be enshrined as expected behavior, and we do not report whether scenarios catch real regressions or quantify the drift path's operational load (flag rate, review burden). A concrete deployment outcome (regressions caught, drift alerts per $1{,}000$ traces) is what would connect the method to value, and is future work.

\paragraph{Perceptual validation is LLM-only.} Both perceptual checks (\S\ref{sec:validation}) use LLM judges, so they form a single family that may share blind spots with the encoder upstream, and we claim no human-judgment family. A small blind \emph{human} audit under the entity-independence rubric (expert judgments on hard within- vs.\ cross-cluster pairs, comparing DTW against the deployed baseline and the symbolic and edit-distance baselines) would give an external anchor for what counts as the same behavior, and is the strongest remaining check. We scope it as future work.
\paragraph{Computational cost.} DTW has $O(N^2 T^2)$ pairwise complexity; on our largest corpus the distance matrix is $\sim$85\% of the $\sim$13-minute recluster (\S\ref{sec:deployment}). Approximate methods (band constraints, PrunedDTW) could reduce this beyond ${\sim}50$k traces.

\paragraph{Homogeneous tool vocabularies.} When an agent uses very few tools (\eg, 3), per-call embedding may not discriminate, as seen in cross-project validation on a software-engineering agent; richer per-call features (sub-argument hashing) are a possible mitigation. The method suits agents with diverse tool vocabularies and order-carrying procedures, and the distance conclusions (\S\ref{sec:experiments}, Appendix~\ref{app:distance}) should be read with this constraint.

\paragraph{Learned representations and recalibration.} The pipeline is deterministic and unsupervised: no ground-truth labels exist, and using the cluster assignments themselves for fine-tuning would be circular, while the deployed system needs bit-identical reproducibility that a retrained model cannot guarantee. A labeled behavioral-equivalence dataset would open the door to contrastive fine-tuning of the per-call encoder, with the validation suite here as the yardstick. Separately, the coverage-gate threshold $\theta$ needs recalibration (AUC~+~Youden's J) when switching encoders; we do not yet automate this.


\section*{Ethical Considerations}

\paragraph{Data provenance and privacy.} Both corpora are production tool-use traces accessed within the operating organization under its data-governance and access-control policies, and traces reaching the LLM segmenter and judges are processed under the same policy that governs the agents' own model calls. Clustering consumes only the tool-call channel (names and arguments), never the user's utterance; user text enters only the held-out cross-modal check (\S\ref{sec:validation}), read by an automated metric. Scenario generation is the one stage that persists real session content, so its store must redact sensitive arguments before writing (\S\ref{sec:deployment}).

\paragraph{Human annotation.} The only human labeling in this work is the 19-session gold set used to score the segmenter (\S\ref{sec:segmentation}), annotated by members of the research team on traffic they were already authorized to access. No external annotators were recruited and no crowd work was commissioned.

\paragraph{Risks and intended use.} ETHOGRAM describes what an agent did, not what it should do. Its catalog mirrors the behavior distribution of observed traffic, so rare behaviors are under-represented and the resulting suite should not be read as a fairness or safety audit. Gating scenarios on at least two distinct users (\S\ref{sec:deployment}) limits per-user inference, and we see no dual-use concern beyond ordinary production observability.

\paragraph{Data availability.} The production corpora are proprietary and cannot be released. We report metric definitions and methodological detail sufficient to reproduce the pipeline on other agent-trace datasets, and we report a fully reproducible result on the public ToolBench corpus (Appendix~\ref{app:extra}).


\bibliography{references}

\appendix
\section{DTW Alignment Illustration}
\label{app:dtwfig}

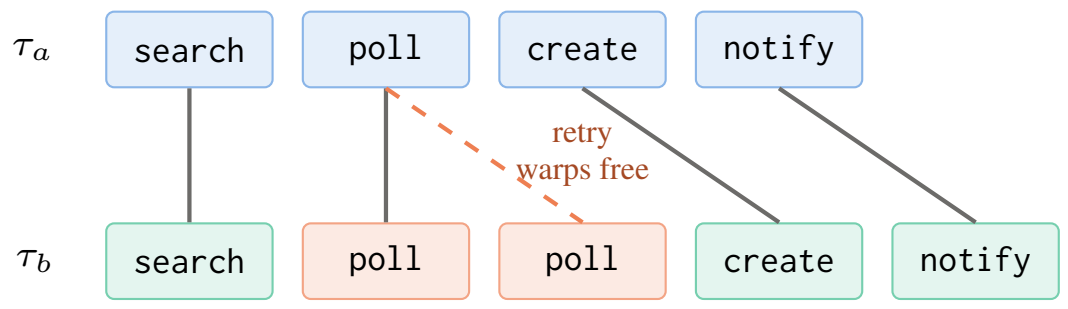
\begin{figure}[h]
\centering
\begin{tikzpicture}[font=\scriptsize, node distance=0pt]
  \tikzset{
    cell/.style={draw, rounded corners=1.5pt, minimum width=11mm, minimum height=5mm, inner sep=1pt, align=center},
    ca/.style={cell, fill=pblue!12, draw=pblue!55},
    cb/.style={cell, fill=paqua!12, draw=paqua!60},
    cr/.style={cell, fill=porange!14, draw=porange!60},
    lnk/.style={pink!85, thick},
    warp/.style={porange!85, thick, dashed},
  }
  \node[ca] (a1) at (0,1.4)     {\texttt{search}};
  \node[ca] (a2) at (1.3,1.4)   {\texttt{poll}};
  \node[ca] (a3) at (2.6,1.4)   {\texttt{create}};
  \node[ca] (a4) at (3.9,1.4)   {\texttt{notify}};
  \node[left=2mm of a1] {$\tau_a$};
  \node[cb] (b1) at (0,0)       {\texttt{search}};
  \node[cr] (b2) at (1.3,0)     {\texttt{poll}};
  \node[cr] (b3) at (2.6,0)     {\texttt{poll}};
  \node[cb] (b4) at (3.9,0)     {\texttt{create}};
  \node[cb] (b5) at (5.2,0)     {\texttt{notify}};
  \node[left=2mm of b1] {$\tau_b$};
  \draw[lnk] (a1.south) -- (b1.north);
  \draw[lnk] (a2.south) -- (b2.north);
  \draw[warp] (a2.south) -- (b3.north);
  \draw[lnk] (a3.south) -- (b4.north);
  \draw[lnk] (a4.south) -- (b5.north);
  \node[porange!70!black, font=\tiny, align=center] at (2.6,0.7) {retry\\warps free};
\end{tikzpicture}
\caption{DTW alignment on two traces of the same behavior. $\tau_b$ polls once more; the dashed link maps both of its \texttt{poll} calls onto $\tau_a$'s single \texttt{poll} at zero cost. A reordering cannot be hidden this way because the alignment must stay monotone.}
\label{fig:dtw_example}
\end{figure}

Figure~\ref{fig:dtw_example} shows DTW's free warping on two short traces that run the same procedure but differ in how many times a status call was polled: both of $\tau_b$'s \texttt{poll} calls map onto $\tau_a$'s single \texttt{poll} at zero added cost, so the retry does not make the traces look different, while a reordering could not be hidden because the alignment must stay monotone.

\section{Why DTW: A Controlled Distance Comparison}
\label{app:distance}

\begin{figure}[h]
\centering
\includegraphics[width=\columnwidth]{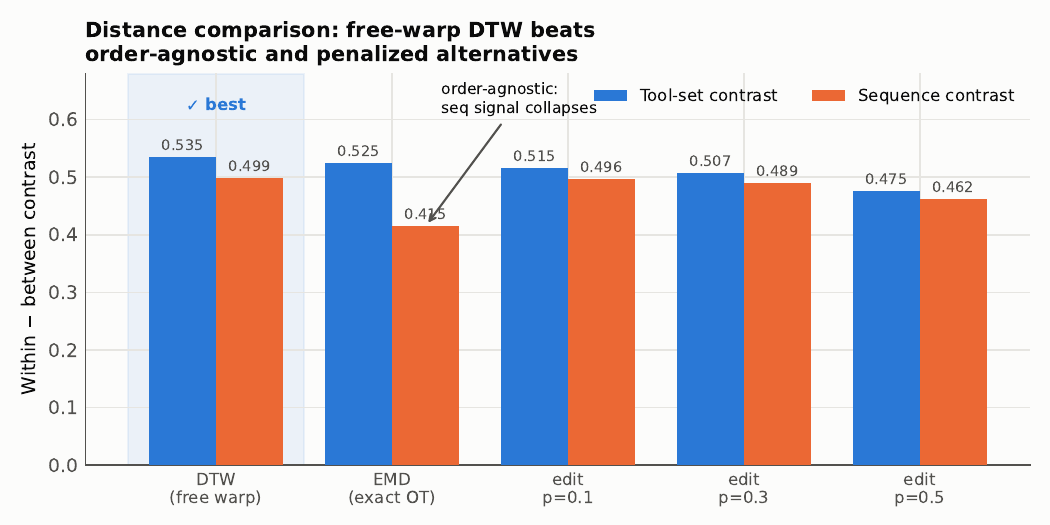}
\caption{Distance comparison on Extended-Agent. DTW's free warping gives the best observed quality/coverage balance: it leads on tool-set contrast and is level with edit ($p{=}0.1$) on sequence contrast (0.499 vs.\ 0.497, within noise), which sheds more coverage to get there. Exact optimal transport ties on tool-set but its sequence contrast collapses (0.415) because it is order-agnostic---the one clean, cross-corpus separation here. Edit distance degrades monotonically as the indel penalty rises.}
\label{fig:bakeoff}
\end{figure}

The distance function is the most consequential design choice, and one where intuition can mislead. A trace is a variable-length sequence of embedding vectors, so the distance must handle variable-length inputs. Two families are plausible: alignment-based distances (DTW, edit distance) that respect order, and transport-based distances (optimal transport, Word Mover's Distance) that match distributions of vectors. We compare them on Extended-Agent (6,800 episodes, Cohere@1536-d embeddings, \texttt{mcs} 3--15 ensemble), holding embedding, corpus, and finalizer fixed and varying only the distance (Figure~\ref{fig:bakeoff}), following the controlled-comparison tradition of time-series classification~\cite{bagnall2017bakeoff,javed2020benchmark}.

\paragraph{Optimal transport loses because it discards order.} Exact Wasserstein-1 distance (POT's \texttt{ot.emd2}~\cite{flamary2021pot,rubner2000emd,peyre2019computationalot,cuturi2013sinkhorn}) over the sets of per-call vectors is competitive on tool-set contrast (0.525) but its sequence contrast collapses to 0.415, the worst in the comparison. EMD's optimal matching is order-agnostic: it may align the first call of one trace with the last of another whenever their embeddings are close, which for agent traces (read-then-write vs.\ write-then-read) discards the signal the clustering depends on. The Relaxed Word Mover's Distance (RWMD)~\cite{kusner2015wmd}, a fast lower bound, is equally order-blind, so order-agnosticism is intrinsic to unregularized transport, not an approximation artifact.

\paragraph{Edit distance loses because it penalizes valid warps.} Levenshtein-style alignment~\cite{navarro2001stringmatching} respects order but charges a penalty $p$ per insertion/deletion. Sweeping $p \in \{0.1, 0.3, 0.5\}$ yields tool-set contrast 0.515 / 0.507 / 0.476, monotonically worse as $p$ rises. Retries and polling loops are pervasive in agent traces, and two traces that differ only in retry count should count as identical; DTW's free warping aligns them at zero cost while the indel penalty punishes them. The monotone degradation shows any nonzero warp penalty hurts this data.

\paragraph{The second corpus.} On IT-Agent (496 traces, identical embedding and finalizer, Table~\ref{tab:bakeoff_b}), exact EMD is again the weakest sequence-aware distance on both axes (0.482 / 0.368) \emph{while shedding the least coverage} (7.9\% noise vs.\ DTW's 15.3\%): it loses even though it declines the fewest traces, so its loss is real structure. DTW's dominance does not fully replicate: penalized edit distance edges DTW on raw tool-set contrast (0.522 at $p{=}0.3$ vs.\ 0.501) but only by shedding far more coverage (23.6\% vs.\ 15.3\%), the coverage-for-contrast trade our matched-coverage discipline discounts. The clean way to settle such a raw-score gap is a matched-coverage $\Delta$ on the traces both distances cluster, exactly as in \S\ref{sec:experiments}; computing it across the full distance family (rather than only for DTW vs.\ the deployed baseline) is future work, so the IT-Agent claim is stated as best \emph{coverage-preserving} distance rather than outright winner. DTW remains the best coverage-preserving sequence-aware distance on both corpora.

\begin{table}[h]
\centering
\caption{Distance comparison on IT-Agent (496 traces); $k$ is the cluster count. EMD is worst on both axes at the least noise \emph{and} the fewest clusters ($k{=}19$ vs.\ DTW's $32$)---a real loss, not a coverage trade, and a signature of over-merging. Edit distance's raw tool-set edge comes with heavy coverage-shedding at a comparable $k$.}
\label{tab:bakeoff_b}
\small
\setlength{\tabcolsep}{4pt}
\begin{tabular}{@{}lcccc@{}}
\toprule
\textbf{Distance} & \textbf{T-set} & \textbf{Seq} & \textbf{Noise \%} & \textbf{$k$} \\
\midrule
DTW (free warp) & 0.501 & 0.394 & 15.3 & 32 \\
Exact EMD & 0.482 & 0.368 & 7.9 & 19 \\
edit $p{=}0.1$ & 0.511 & 0.380 & 17.7 & 32 \\
edit $p{=}0.3$ & 0.522 & 0.413 & 23.6 & 31 \\
edit $p{=}0.5$ & 0.515 & 0.451 & 27.2 & 39 \\
\bottomrule
\end{tabular}
\end{table}

The robust, cross-corpus finding is that order-agnostic transport is the worst sequence-aware distance on both corpora, so the OT family is the wrong tool when execution order carries behavioral signal; DTW is the best or tied-best distance on both axes on Extended-Agent, and the best coverage-preserving distance on IT-Agent.

\section{Full Elastic-Distance Comparison}
\label{app:elastic}

We extended the comparison to the full elastic-distance family the time-series literature treats as DTW's natural competitors, on the identical Extended-Agent setup. Each competitor was tuned on a held-out 1{,}500-episode subsample and run at full scale with its best configuration (Table~\ref{tab:elastic_zoo}).

\begin{table}[h]
\centering
\caption{Elastic-distance comparison on Extended-Agent (6,800 episodes, Cohere@1536-d, \texttt{mcs} 3--15), each at its best subsample-tuned configuration; $k$ is the cluster count (not recorded for the EMD run). DTW is best or tied-best on both axes at a mid-range $k$; OPW ties on tool-set but its sequence contrast falls to the order-agnostic EMD level. Reading contrast together with $k$ guards against rewarding over-merging: LCSS scores worst at the fewest clusters, while MSM's higher $k$ comes with lower contrast.}
\label{tab:elastic_zoo}
\small
\setlength{\tabcolsep}{4pt}
\begin{tabular}{@{}lcccc@{}}
\toprule
\textbf{Distance} & \textbf{T-set} & \textbf{Seq} & \textbf{Noise \%} & \textbf{$k$} \\
\midrule
DTW (free warp) & \textbf{0.535} & \textbf{0.499} & 51.5 & 245 \\
TWED ($\nu{=}0.001,\lambda{=}0.5$) & 0.514 & 0.490 & 58.3 & 276 \\
OPW ($\lambda_1{=}1,\lambda_2{=}0.1$) & 0.533 & 0.432 & 53.8 & 271 \\
MSM ($c{=}0.5$) & 0.475 & 0.464 & 48.5 & 323 \\
EDR ($\epsilon{=}0.3$) & 0.458 & 0.431 & 61.4 & 294 \\
LCSS ($\epsilon{=}0.3$) & 0.409 & 0.327 & 54.0 & 222 \\
\midrule
Exact EMD & 0.525 & 0.415 & 52.5 & --- \\
\bottomrule
\end{tabular}
\end{table}

TWED approaches DTW on sequence contrast (0.490 vs.\ 0.499) but sheds seven more points of coverage and trails on tool-set contrast, not genuine parity. OPW settles the order-aware-transport question: it ties DTW on tool-set contrast (0.533 vs.\ 0.535) but its sequence contrast collapses to 0.432, back at the order-agnostic EMD level. An explicit order-preserving prior recovers set-level structure yet still misses execution order in a way free-warp alignment does not, so the negative transport finding survives the transport family's best attempt to reintroduce order. The sweep is single-corpus (Extended-Agent); replicating it on IT-Agent remains open (Limitations).

\section{Additional Experiments}
\label{app:extra}

\begin{figure}[h]
\centering
\includegraphics[width=\columnwidth]{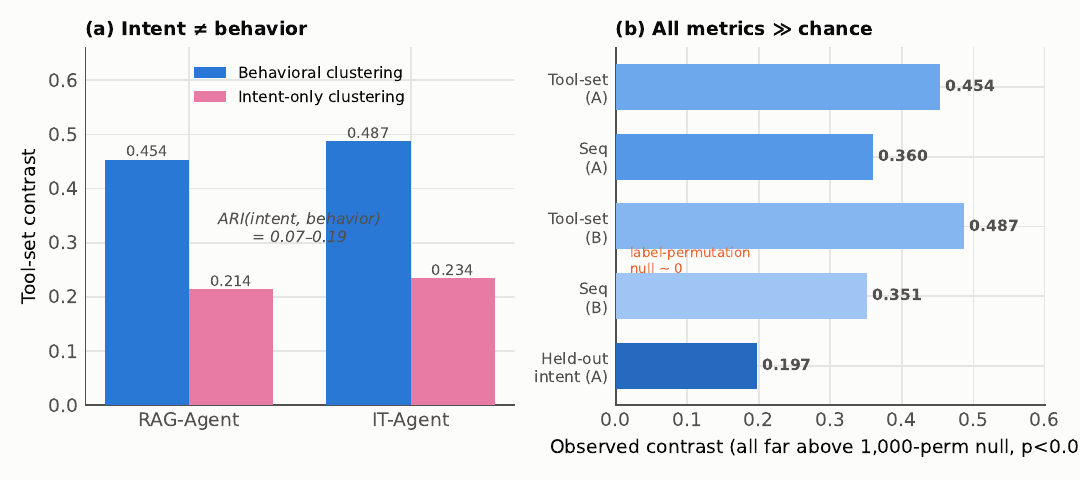}
\caption{(a) Behavioral clustering achieves far higher tool-set contrast than clustering on intent text alone; the two partitions barely agree (ARI $0.07$--$0.19$), confirming intent and behavior are near-orthogonal axes (\S\ref{sec:problem}). (b) Every deterministic metric on both agents lands far above a $1{,}000$-permutation null ($p<0.001$; bars show the observed contrast against the near-zero label-permutation null, not a $z$-score); the held-out intent contrast, a modality never shown to the clusterer, is an independent cross-modal sanity check.}
\label{fig:ortho}
\end{figure}

\paragraph{Serializer ablations.} Every ablation produces flat contrast on both corpora (Table~\ref{tab:ablations}), so the pipeline sits on a robust plateau; the one exception is dropping read-\emph{calls} on RAG-Agent, which is catastrophic (ARI 0.06, 85\% to noise), because a RAG assistant's reads are its behavioral signal (\S\ref{sec:experiments}).

\begin{table}[h]
\centering
\caption{Serializer ablations: tool-set / sequence contrast (higher is better). Both structural axes move together across variants. $^*$Coverage-shed (noise $+2.5$pp); $^\dagger$catastrophic (ARI 0.06).}
\label{tab:ablations}
\small
\setlength{\tabcolsep}{4pt}
\begin{tabular}{@{}lcccc@{}}
\toprule
& \multicolumn{2}{c}{\textbf{RAG-Agent}} & \multicolumn{2}{c}{\textbf{IT-Agent}} \\
\cmidrule(lr){2-3}\cmidrule(lr){4-5}
\textbf{Variant} & \textbf{T-set} & \textbf{Seq} & \textbf{T-set} & \textbf{Seq} \\
\midrule
Deployed-Baseline & 0.454 & 0.360 & 0.487 & 0.351 \\
dw=0.5 & 0.488 & 0.388 & 0.480 & 0.353 \\
dw=0.9 & 0.442 & 0.356 & 0.472 & 0.353 \\
No read-results & 0.462 & 0.375 & 0.483 & 0.363 \\
Truncate-20 & 0.524$^*$ & 0.412 & 0.491 & 0.364 \\
No read-calls & \textbf{0.415}$^\dagger$ & \textbf{0.299}$^\dagger$ & 0.487 & 0.375 \\
\bottomrule
\end{tabular}
\end{table}

\begin{figure}[h]
\centering
\includegraphics[width=\columnwidth]{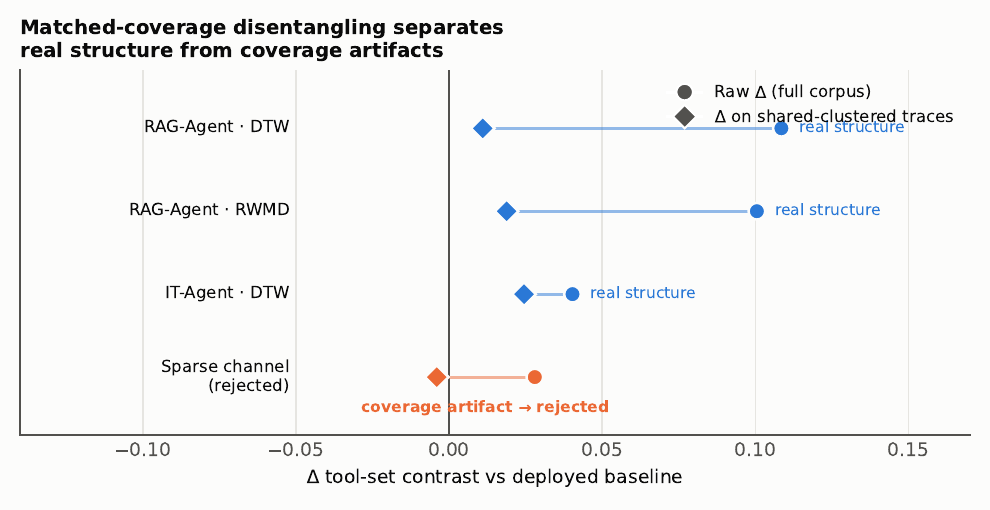}
\caption{Matched-coverage disentangling (\S\ref{sec:experiments}). Circle: raw $\Delta$ contrast over the full corpus; diamond: $\Delta$ recomputed on only the traces \emph{both} methods clustered. A diamond that stays positive means real structure; one collapsing toward zero means a coverage artifact. DTW and RWMD keep a positive shared-set $\Delta$; the rejected sparse channel's gain vanishes.}
\label{fig:matched}
\end{figure}

\begin{figure}[h]
\centering
\includegraphics[width=\columnwidth]{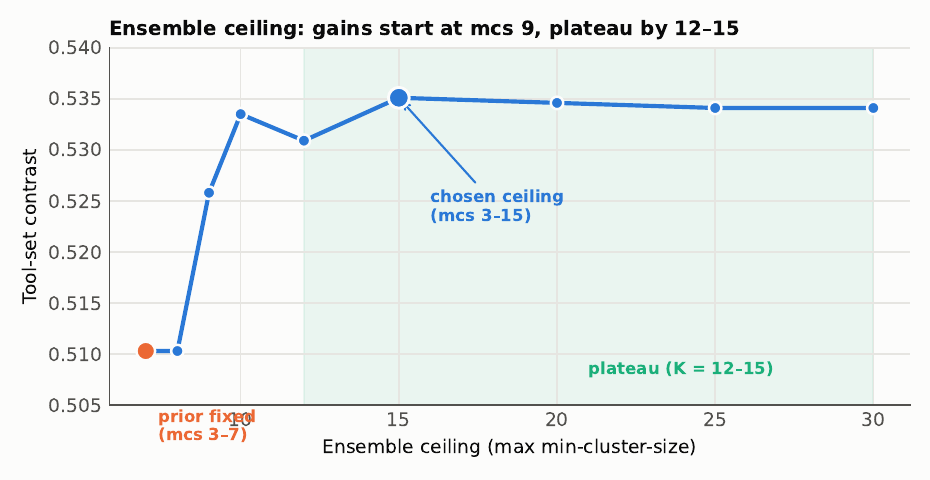}
\caption{Ensemble-ceiling sweep on Extended-Agent (\S\ref{sec:experiments}). Tool-set contrast is inert below \texttt{mcs} 9 (the prior fixed ceiling was 3--7, orange), rises through 9--12, and plateaus at 12--15. The coverage-guarded knee selects 15 here; its location is corpus-size-dependent, so the deployed system recomputes it per run.}
\label{fig:ceiling}
\end{figure}

\paragraph{Noise decomposition and second-pass recovery.} Both corpora carry substantial noise, of different character. On RAG-Agent, 94.9\% of noise traces share their tool set with at least three other noise traces (structured noise, a large low-purity pool of knowledge-base searches differing only in query arguments), so its high noise is a coverage/recall gap, not a purity failure. On IT-Agent only 30.3\% of noise is so shared. An additive second pass that re-clusters only the noise submatrix recovers 1{,}485 of 4{,}901 RAG-Agent noise traces (into 198 new clusters, dropping noise 64.8\%$\to$45.2\%) and 54 of 66 on IT-Agent (13.3\%$\to$2.4\%); recovered clusters have lower but positive contrast (0.381 / 0.438). The pass never touches the primary clusters, preserving determinism.

\paragraph{Cross-encoder validation.} Cohere embed-v4 and BGE-M3 reach statistical parity under per-call~+~DTW: matched-coverage $\Delta < 0.005$, partition ARI $0.86$ on shared-clustered traces, and Cohere dimension is quality-free (256-d to 1536-d all give contrast 0.521--0.525). Cohere provides $+6$ points of coverage on RAG-Agent at identical quality, a legitimate operational advantage.

\paragraph{Blind LLM-panel audit.} Eight independent judges evaluated 16 disagreement regions between DTW and the deployed baseline under the locked entity-independent rubric (labels hidden). Mean absolute coherence was DTW $4.71{\pm}0.55$ vs.\ deployed-baseline $4.57{\pm}0.59$ (1--5 scale); head-to-head DTW 9, deployed-baseline 6, tie 1. At $n{=}16$ neither is significant (exact binomial $p{=}0.61$ two-sided; coherence $p{\approx}0.34$, Cohen's $d{=}0.25$; both ceiling-loaded). The audit corroborates that DTW does not degrade judge-assessed coherence and illustrates the deployed baseline's characteristic failure mode (entity-level over-splits, separating ``reset mailbox for user A'' from ``for user B''), but does not establish a significant member-level preference. Each region was rated by one judge (disjoint assignment), so no inter-rater coefficient is computable.

\paragraph{Does the embedding earn its cost? A symbolic baseline.} Agent tool names form a small closed alphabet, so one could cluster directly on symbolic tool-name structure with no embedding. On IT-Agent, under the identical \texttt{mcs} 3--15 finalizer (Table~\ref{tab:symbolic}), symbolic clustering \emph{inflates} tool-set contrast (0.659 vs.\ 0.501) because that metric is computed on the very tool-name features the symbolic distance optimizes, a real hazard: the structural metrics, taken alone, can be gamed by construction. Two properties contain it. A combined set+sequence symbolic distance beats the embedding on both structural axes only by collapsing to $k{=}6$ clusters (one 432-trace mega-cluster); at healthy granularity ($k{\ge}25$) it falls short on sequence contrast, so no symbolic configuration games both axes while preserving granularity. Coverage alone would not catch this over-merge, since the $k{=}6$ partition has \emph{lower} noise (3\%) than the embedding; the cluster count and largest-cluster size are what expose it, so we report $k$ and noise together in Table~\ref{tab:symbolic}.

\begin{table}[h]
\centering
\caption{Symbolic (no-embedding) baselines on IT-Agent vs.\ per-call embedding~+~DTW. Symbolic inflates the tool-name-derived metrics by construction but collapses on the held-out intent axis it cannot optimize.}
\label{tab:symbolic}
\small
\setlength{\tabcolsep}{4pt}
\begin{tabular}{@{}lccccc@{}}
\toprule
\textbf{Method} & \textbf{k} & \textbf{Noise} & \textbf{T-set} & \textbf{Seq} & \textbf{Intent} \\
\midrule
Per-call + DTW & 32 & 15\% & 0.501 & 0.394 & \textbf{0.076} \\
Symbolic set-Jaccard & 28 & 8\% & \textbf{0.659} & 0.391 & 0.019 \\
Symbolic seq-edit & 6 & 3\% & 0.624 & \textbf{0.658} & $-0.003$ \\
\bottomrule
\end{tabular}
\end{table}

\paragraph{An LLM upper bound: what a frontier model recovers unaided.} A sharper challenge than the symbolic baseline is whether the clustering machinery is needed at all: given a capable model, why not read every trace with an LLM and ask what the agent is doing? We build this pure-LLM upper bound (a ``skyline'') on 6{,}806 organic Extended-Agent episodes with Opus-class inference in two stages---an entity-agnostic behavior label per episode, then a single LLM call that consolidates the distinct labels into a canonical taxonomy---holding ETHOGRAM's segmentation fixed so only grouping and naming vary. As a direct answer to \emph{what is the agent doing} the skyline is strong: it recovers a compact repertoire (47--66 behaviors) covering 98.5--99.7\% of episodes, dominated by knowledge-base search (57--58\% of all episodes), and the behavior frequency ordering is highly stable (Spearman $0.912$). Its tool-set contrast is positive and well beyond a size-preserving permutation null ($0.251$ vs.\ null mean $0.004$, $z\approx12$), but \emph{lower} than the tool-based clustering above ($0.535$): the LLM groups coarsely by semantic purpose (one $57\%$ mega-cluster, ${\sim}1\%$ noise), so it is a \emph{semantic} ceiling, not a tool-structural one, and it is near-orthogonal to the deployed partition (ARI $0.048$).

\begin{figure}[h]
\centering
\includegraphics[width=\columnwidth]{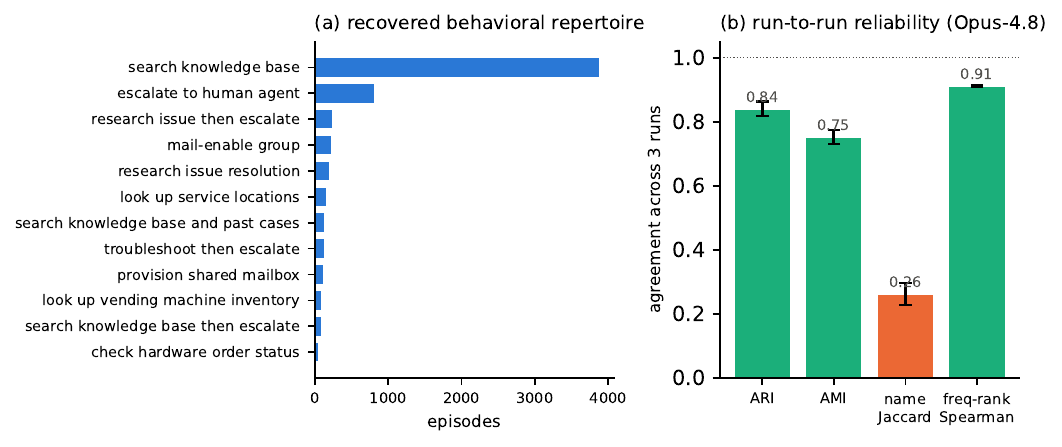}
\caption{Pure-LLM upper bound on Extended-Agent (6{,}806 organic episodes, three independent runs). (a) The recovered behavioral repertoire, ranked by episode volume---a legible answer to ``what is my agent doing.'' (b) Run-to-run agreement: episode \emph{grouping} is stable (ARI $0.84$, AMI $0.75$) and the frequency profile is stable (Spearman $0.91$), but the taxonomy's \emph{names} are not (name Jaccard $0.26$, orange), because the single consolidation call resolves the same groups to different granularities (47--66 behaviors) on different runs.}
\label{fig:llmskyline}
\end{figure}

\paragraph{Why the ceiling does not replace the pipeline.} Three properties disqualify the pure-LLM approach as the production mechanism, and each is exactly what the ETHOGRAM design answers. \emph{Cost}: ${\sim}20{,}400$ model calls per full pass. \emph{Non-determinism}: across three runs, grouping agreement is only ARI $0.84$ and name agreement $0.26$, so the same corpus yields a different taxonomy each run---incompatible with a regression gate and cross-batch reconciliation that require bit-identical reruns (the deterministic pipeline is ARI $1.0$ by construction). The LLM is the right tool for \emph{naming} a discovered cluster, not for \emph{defining} the partition. \emph{Unreliable novelty}: using real timestamps recovered by joining episodes to session traces (a narrow ${\sim}5$-day window, 2026-07-09 to 07-13, split at the median), the behavior distribution is essentially unchanged across halves and this is stable across runs (Jensen--Shannon divergence $0.019{\pm}0.005$), a reliable answer to \emph{is my agent still behaving the same}; but \emph{novel} behaviors flagged in the later window agree poorly across runs (novel-set Jaccard $0.24$, ${<}0.5\%$ of volume), so \emph{has my agent done something new} is precisely where the ceiling is least trustworthy---the candidates sit at the labeling noise floor and the short window carries little real drift. A cheap, deterministic coverage gate over a longer horizon is the appropriate mechanism, not per-trace LLM re-labeling. The skyline nonetheless confirms the paper's premise top-down: an unconstrained frontier model recovers a small, stable behavioral repertoire from organic traffic, so the structure is real; the contribution is recovering it cheaply, reproducibly, and with a trustworthy novelty signal.

\begin{figure}[h]
\centering
\includegraphics[width=0.82\columnwidth]{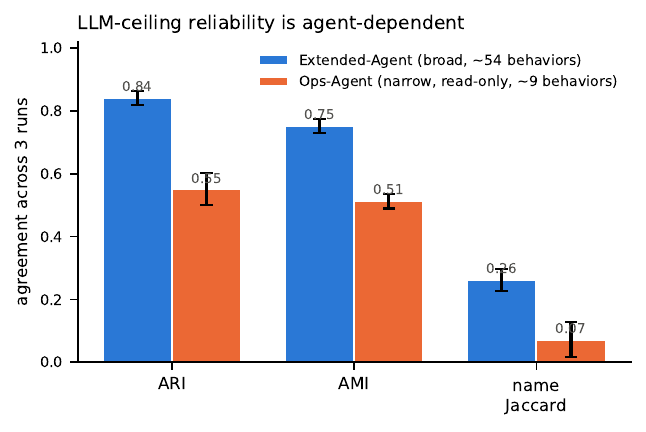}
\caption{Run-to-run agreement of the pure-LLM ceiling on two agents ($\pm1$ s.d.\ over the three run-pairs). Episode grouping is far more reliable on the broad Extended-Agent (ARI $0.84$) than on the narrow read-only Ops-Agent (ARI $0.55$), whose few semantically-adjacent behaviors the taxonomy step resolves differently each run; taxonomy \emph{names} are unstable on both (Jaccard $0.26$ / $0.07$). Reliability is agent-dependent, so the LLM cannot serve as a deterministic partition definer regardless of corpus.}
\label{fig:crossagent}
\end{figure}

\paragraph{Cross-agent: a read-only agent.} Repeating the protocol on Ops-Agent, a \emph{read-only} monitoring/diagnostics agent (3{,}284 organic episodes), yields a narrow read-dominated repertoire (${\sim}9$ behaviors, ${\sim}100\%$ coverage: \emph{investigate system alarms} $41\%$, \emph{investigate system health metrics} $38\%$, then order-rate and diagnostic analytics). The ceiling is markedly \emph{less} reliable here: pairwise ARI $0.550$ (vs.\ $0.840$), name Jaccard $0.072$, and the kept-behavior count swings 5--9 across runs (one run collapses $9\to5$), with tool-set contrast $0.164$. When behaviors are few and semantically adjacent, the consolidation step has more discretion and exercises it differently each run---so the pure-LLM approach's reliability is \emph{agent-dependent} (Figure~\ref{fig:crossagent}), reinforcing that it cannot be trusted as a deterministic partition definer.

\begin{figure}[h]
\centering
\includegraphics[width=\columnwidth]{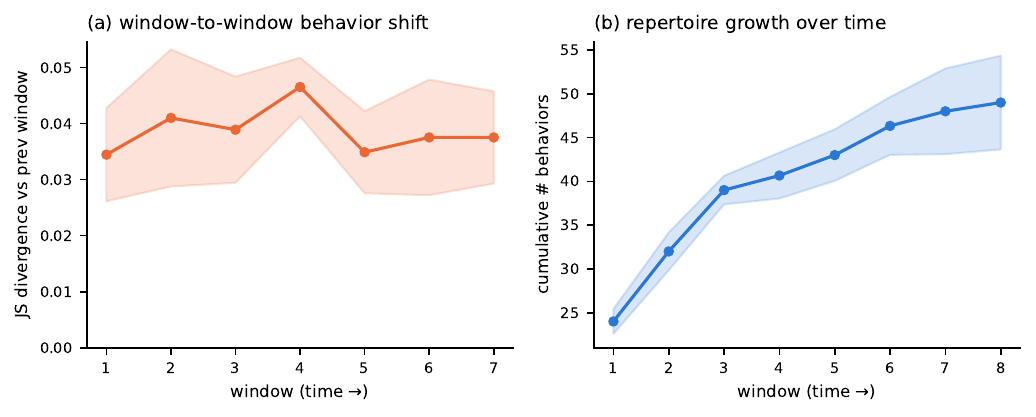}
\caption{Moving-window drift on Extended-Agent (eight equal-count time-ordered windows, three runs, band $\pm1$ s.d.). (a) Window-to-window Jensen--Shannon divergence of the behavior distribution stays low ($\approx0.04$): the behavior mix is stable over the observed window. (b) The cumulative repertoire keeps growing ($24\to49$) as the tail extends. Both corpora are short-horizon bursts, so this demonstrates the mechanism, not longitudinal drift.}
\label{fig:drift}
\end{figure}

\paragraph{Moving-window drift.} Sorting episodes by real time into eight equal-count windows and tracking the behavior distribution window-to-window (cached labels + timestamps, no extra LLM calls, aggregated over the three runs; Figure~\ref{fig:drift}): on Extended-Agent the adjacent-window Jensen--Shannon divergence is low and stable (mean $0.039$) while the cumulative repertoire grows $24\to49$ with new behaviors per window decelerating, consistent with the saturation result; on Ops-Agent it is higher with occasional spikes (mean $0.081$, peaks $0.19$) at a fixed repertoire, so the method detects a shift in the behavior \emph{mix}, not only new behaviors. Neither corpus affords a dense long window (Extended-Agent ${\sim}5$ days; Ops-Agent ${\sim}87\%$ within a final ${\sim}3$-day burst), so this establishes the drift \emph{mechanism} and its run-to-run reliability rather than longitudinal drift; a longer dense collection window remains future work.

\paragraph{Public-corpus reproducibility.} On ToolBench (2{,}000 traces, BGE-M3 dense embeddings), the full pipeline gives a reproducible result: tool-set contrast $0.219$ (bootstrap 95\% CI $[0.182, 0.240]$; $p<0.001$ against a $1{,}000$-permutation null). The absolute contrast is far below our production corpora (RAG-Agent $0.562$) and noise is high (74\%), because ToolBench is a task-diversity benchmark: 95\% of traces have a unique tool set and only 16 tool sets recur three or more times. A benchmark built to maximize task diversity is structurally the wrong setting for a method that exploits behavioral \emph{redundancy}, so the public number is a significant-but-weak signal in exactly the regime our premise predicts is hard.

\begin{figure}[h]
\centering
\includegraphics[width=\columnwidth]{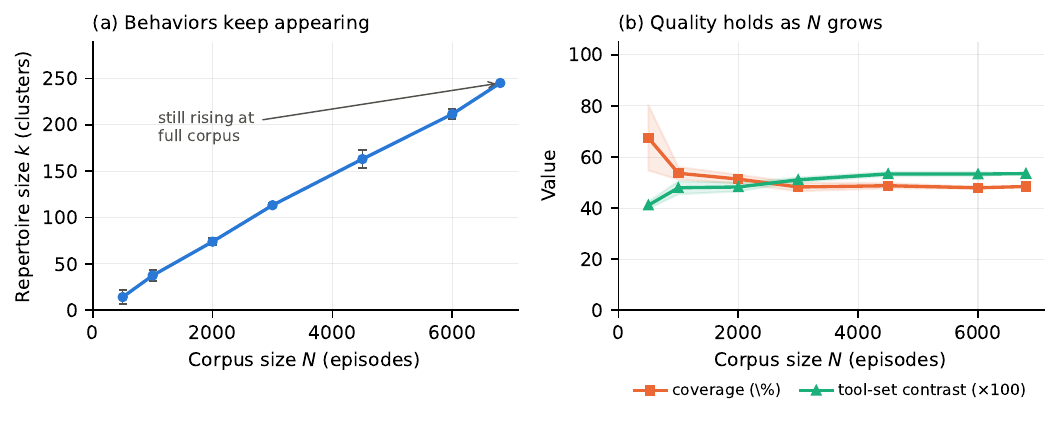}
\caption{Behavioral saturation on Extended-Agent (cached-data subsampling, four seeds per point; error bars $\pm 1$ s.d.). (a) Repertoire size $k$ grows near-linearly and is still rising at the full corpus. (b) Coverage and tool-set contrast (rescaled $\times 100$) level off by $N{\approx}2{,}000$: clustering \emph{quality} saturates early even though the \emph{repertoire} does not.}
\label{fig:saturation}
\end{figure}

\paragraph{How much traffic is enough? A saturation view.} Subsampling Extended-Agent at increasing $N$ (four seeds per point, fixed finalizer) shows the repertoire does \emph{not} plateau: recovered behaviors grow from ${\sim}14$ at $N{=}500$ to 245 at the full ${\sim}6{,}800$ episodes and are still rising, while coverage and contrast level off by $N{\approx}2{,}000$ (Figure~\ref{fig:saturation}). Quality stabilizes early, so the method is usable well before the full traffic history accumulates, while new behaviors keep appearing as the \emph{sampled volume} grows. We are careful about what this does and does not show: the subsampling is random, so it speaks to repertoire size versus sample size, not to behavior changing over time. It is consistent with an open-ended behavior space but is not temporal evidence; a past-versus-future split on the same corpus is the test that would establish drift chronologically, and it remains open.

\section{LLM-Judge Protocol}
\label{app:judge}

Both LLM-based checks in \S\ref{sec:validation} use the same judge model and are run method-blind: cluster provenance and method labels are stripped before the judge sees any trace. The panel audit uses eight independent judge instances; each region is scored once (disjoint assignment), so no inter-rater coefficient is computed. Traces are presented as their serialized tool-call sequences (tool names, kept arguments, truncated results), with entity-specific arguments visible so the judge can apply the entity-independence rubric.

\paragraph{Judge model.} Both LLM checks use Claude Sonnet, accessed through a hosted API and queried at temperature~0 with a fixed system prompt; the panel audit runs eight independent judge instances.

\paragraph{Entity-independence rubric (locked).} The rubric shown to every judge:
\begin{quote}\small
Two tool-use traces execute the \emph{same behavioral procedure} if they call the same tools, with the same argument \emph{roles}, in a compatible order, even when the specific entities differ (different users, groups, resources, or IDs). Judge the \emph{identity of the task}, not the similarity of the goal wording or the specific entity names. Resetting the mailbox quota for user~A and for user~B is the \emph{same} scenario.
\end{quote}

\paragraph{Intrusion prompt.} The judge is shown $N{=}3$ traces drawn from one cluster and one intruder drawn from a different-behavior cluster, in randomized order:
\begin{quote}\small
Below are four tool-use traces. Three execute the same behavioral procedure; one is different. Applying the rubric above, identify the trace that does \emph{not} belong and give a one-sentence reason. Output only the index of the odd trace.
\end{quote}

\paragraph{Panel-audit prompts.} Each judge performs two tasks on method-blind material. Absolute coherence, per cluster:
\begin{quote}\small
Rate how coherent this cluster of tool-use traces is as a single behavioral scenario, on a 1--5 scale (1 = unrelated procedures grouped together; 5 = all traces execute the same procedure, differing only in entities). Apply the entity-independence rubric. Output an integer 1--5 and a one-sentence justification.
\end{quote}
Head-to-head preference, on a disagreement region (the set of traces the two methods partition differently):
\begin{quote}\small
Here are two alternative groupings, A and B, of the same set of tool-use traces. Under the entity-independence rubric, which grouping better reflects distinct behavioral procedures? Answer A, B, or tie, with a one-sentence reason.
\end{quote}

\end{document}